\documentclass[a4paper,10pt]{edpsci} %
\usepackage{amsmath}
\usepackage{amssymb}
\usepackage{graphicx}
\usepackage{epstopdf}
\usepackage[utf8]{inputenc}
\usepackage[%
    backend=biber,%
    style=numeric,%
    doi=true,%
    url=false,%
    isbn=false,%
    sorting=none, %
    maxcitenames=2, 
    maxbibnames=12,
    minbibnames=3
]{biblatex}
\usepackage{hyperref}

\usepackage[english]{babel}
\usepackage[T1]{fontenc}

\hypersetup{colorlinks=true,citecolor=blue,urlcolor=blue,linkcolor=blue}

\usepackage{csquotes}
\usepackage[
    per-mode=symbol, 
    range-phrase={--}, 
    range-units=single,
    print-unity-mantissa = false  %
]{siunitx}
\usepackage{booktabs}
\usepackage[]{threeparttable}

\journalname{Acta Acustica}

\articletype{Research article}

\begin{document}

\title{Guided wave spectral monitoring for defect detection in moving wires}

\author{
    G.\ Watzl\inst{1}\correspondingauthor{\email{georg.watzl@recendt.at}}
    \and
    W.\ Haderer\inst{1}%
    \and
    K.\ Meirer\inst{1}%
    \and
    E.\ Scherleitner\inst{1}%
    \and
    D.\ Katzler\inst{2}
    \and
    J.\ Kronsteiner\inst{3}
    \and
    C.\ Grünsteidl\inst{1}
}

\authorrunning{G.\ Watzl et al.}

\institute{
    Research Center for Non Destructive Testing (RECENDT) GmbH, Altenberger Straße 69, 4040 Linz, Austria
    \and
    Gebauer \& Griller Kabelwerke GmbH, Laaer Straße 145, 2170 Poysdorf, Austria
    \and
    LKR Light Metals Technologies, Austrian Institute of Technology, Lamprechtshausenerstraße 61, 5282 Ranshofen, Austria
}

\abstract{
    Wire manufacturing commonly relies on multi-stage drawing, during which embedded defects may cause wire breakage and production interruptions. 
    This motivates non-destructive inspection methods capable of detecting defects in moving wires between drawing stages.

    We present an ultrasonic guided-wave monitoring approach that exploits the inherent motion of the wire as a scanning mechanism. 
    As a defect moves relative to fixed excitation and detection positions, the changing propagation paths of incident and scattered waves produce characteristic position-dependent structures in the measured space–time data. 
    A local two-dimensional Fourier transform yields a spatiotemporal spectrum whose scattering-related branches correspond to sums or differences of the incident and scattered modal wavenumbers, depending on the relative defect position.

    Laser-ultrasonic measurements on aluminum wires containing artificial defects demonstrate the formation and position-dependent evolution of these spectral signatures. 
    The results show that local spectral analysis can improve the visibility of weak defect-scattered signals compared with the original space–time representation.

    The finite spatial analysis window enables continuously updated spectral evaluation, providing a basis for future in-line monitoring applications. 
    Beyond defect detection, the resulting spectral signatures may also provide information for defect localization and classification. 
    The underlying monitoring principle is not restricted to laser ultrasound.
}


\maketitle

\section{Introduction}

\subsection{Motivation: defect detection during wire drawing}

Aluminum (Al) alloy wires are widely used as electrical conductors because of their low density, favorable cost-to-conductivity ratio, and adequate mechanical performance \cite{Barber1994AlConductors}.
In particular, aluminum-based conductors are well established in overhead power transmission and gaining adoption in the automotive industry \cite{Laurino2014AlWires}. 

A major challenge in aluminum-alloy wire manufacturing is the presence of defects introduced during casting and subsequent processing. 
Oxide inclusions (e.\,g., Al$_2$O$_3$), intermetallic particles (e.\,g., AlFeSi), and solidification-related voids can remain embedded within the material and persist through rolling and wire drawing \cite{Karabay2018AlWireBreak, Khaliq2017AlWireMelt}.
Such defects act as local stress concentrators and can lead to wire breakage during production \cite{Karabay2018AlWireBreak, Khaliq2017AlWireMelt}.
A wire break during drawing interrupts production and may require re-threading of the line. 
Detecting such defects before they become mechanically critical is therefore important for process reliability and manufacturing efficiency.

Inspection between successive drawing stages can be performed while the product is still a single wire with approximately cylindrical geometry.
As the wire cross-section is reduced, embedded defects may approach the surface, while continued deformation can increase the risk of breakage in subsequent drawing stages.
For applications primarily concerned with improving wire-drawing reliability, inspection after stranding or braiding would therefore occur too late to prevent such production interruptions.
Inspection at this stage also avoids the additional wave-propagation and interpretation complexity associated with the stranded or braided configurations of many final cable products \cite{Treyssede2010MWHelicalGEWs, Schaal2016GwCableDamage, Zhang2019WireGW}.
The present work therefore considers the detection of embedded defects directly in the moving single wire between drawing stages.

\subsection{Challenges of inspection on moving wires}

A practical in-line inspection system must combine sensitivity to localized defects with the ability to operate on a wire moving continuously through the production line.
Typical drawing speeds can be on the order of several \si{\meter\per\second} \cite{Korkmaz2025WireDrawing}, which introduces a direct relationship between acquisition rate and spatial sampling.
For a measurement repetition rate $f_\mathrm{rep}$ and a constant wire velocity $v_\mathrm{w}$, successive acquisitions correspond to material positions separated by
\begin{equation}
    \Delta x = \frac{v_\mathrm{w}}{f_\mathrm{rep}}.
    \label{eq:spatial_sampling_intro}
\end{equation}
For example, at $v_\mathrm{w}=\qty{10}{\meter\per\second}$ and $f_\mathrm{rep}=\qty{1}{\kilo\hertz}$, the wire advances by \qty{10}{\milli\meter} between consecutive measurements.
For inspection methods with a small local testing volume, such an increment can leave substantial gaps between successively inspected material regions and increase the probability that a local defect will be overlooked between measurements.
Point-by-point approaches such as pulse--echo ultrasound or resonant ultrasound spectroscopy \cite{Migliori1997RUS} may therefore require substantially higher repetition rates, larger interrogation volumes, or parallel sensing arrangements for operation at high wire speeds. 

For guided-wave monitoring, the relevant spatial scale is not necessarily the physical size of the defect itself.
A localized defect can scatter elastic waves over propagation distances that are much larger than its own dimensions, so that the resulting wavefield may remain detectable without resolving the defect directly by point-by-point sampling.
Nevertheless, increasing acquisition speed generally reduces the time available for averaging and places constraints on the accessible signal-to-noise ratio and spatial bandwidth.

\subsection{Guided waves for wire inspection}

Guided elastic waves are well suited to elongated components because the component boundaries confine the elastic field and permit propagation over distances that are large compared with the transverse dimensions of the waveguide \cite{Rose2014, Ling2017review}. 
Guided-wave methods have therefore been investigated for long-range part inspection \cite{Cawley2024LongRangeGEWReview} of components such as bars \cite{Hayashi2003BarDispersionSAFE}, rails \cite{Ge2022}, pipes \cite{Rose2008}, and also wires \cite{Schaal2016GwCableDamage, Zhang2017Wire, Zhang2019WireGW, Park2020WireInspection}.
In cylindrical geometries, the elastic field is described by families of longitudinal, torsional, and flexural modes with frequency-dependent phase- and group velocities \cite{Gazis1959CylindersGewTheory, Hayashi2003BarDispersionSAFE}.

For the present application, the dispersion characteristics of the investigated wire are useful for interpreting the spectral features observed in the monitoring measurements.
The dispersion relation is therefore characterized experimentally and compared with a cylindrical waveguide model before the moving-wire measurements are considered.

Inspection of a continuously moving wire also places constraints on the transducer technology.
Contact-based ultrasonic methods require either sliding contact or a coupling medium \cite{Schenk2012Stangen}, which complicates their use during wire drawing.
Contact-free methods are therefore of particular interest.
Electromagnetic acoustic transducers (EMATs) have been investigated for ultrasonic inspection of wires and wire ropes \cite{Rossteutscher2024RopeEMAT, Park2020WireInspection}, while eddy-current methods provide an alternative contact-free approach for in-line inspection of conductive wires \cite{Bae2001WireEddyCurrent}.

In the present study, laser ultrasound (LUS) is used for contact-free generation and detection of guided waves \cite{Monchalin2007LaserUltrasonics}.
LUS methods have previously been applied to guided-wave measurements in wires and wire structures \cite{Rizzo2004WireLUS, Schaal2016GwCableDamage}.
The broadband excitation and optical detection are particularly useful for investigating the guided-wave response over a wide frequency range and for establishing the measurement requirements of the proposed monitoring approach.
The underlying principle is not restricted to laser ultrasound, and other transducer concepts may be used if they provide sufficient guided-wave excitation, detection sensitivity, bandwidth, and acquisition rate.

\subsection{Contribution of this work}

In typical guided-wave dispersion measurements, the source or receiver is scanned relative to the specimen in order to sample the wavefield along a spatial coordinate \cite{Alleyne1991FT, Michaels2011FrequencyWavenumber, Flynn2013LocalWavenumber}. 
In contrast, in the approach presented here, excitation and detection remain fixed while the motion of the wire changes the position of a defect relative to the measurement system.
The defect therefore acts as a moving scatterer: the propagation paths of the incident and scattered waves change with defect position, producing characteristic variations in phase and arrival time.
These variations are evaluated in a local spatiotemporal spectrum and used as a defect indication. 

The concept is demonstrated using two complementary measurement configurations.
Continuous-motion measurements demonstrate monitoring during uninterrupted wire translation, while an enhanced-sensitivity stop-and-go configuration with increased averaging and smaller optical spots is used to investigate weaker scattering responses over a larger usable frequency and spatial-frequency range.

\section{Guided-wave characterization and monitoring principle}

\subsection{Guided-wave dispersion of the investigated wire}

\begin{figure*}[htbp]
    \centering
    \includegraphics[width=\linewidth]{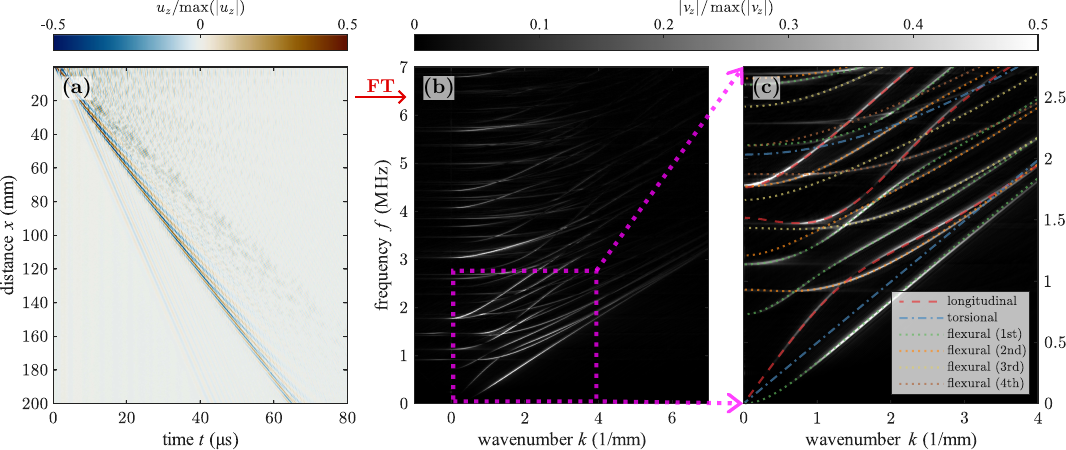}
    \caption{Guided-wave dispersion characterization of the investigated wire.
    (a) Spatiotemporal wavefield of the surface-normal displacement \(u_z\), obtained by varying the excitation position relative to the wire along its axis.
    (b) Experimental frequency--wavenumber spectrum of the surface-normal particle velocity \(v_z=2\pi\mathrm{i} f u_z\), obtained by a two-dimensional Fourier transform (FT) of the wavefield.
    (c) Enlarged view of the dispersion spectrum with superimposed theoretical dispersion curves calculated using GEWtool \cite{GEWtool}.
    Longitudinal, torsional, and flexural modes up to the fourth circumferential order are shown using the optimized parameters listed in \autoref{tab:dispersion_material_characterization}.}
    \label{fig:wire_dispersion_detail}
\end{figure*}

Before considering the moving-wire measurements, the guided-wave modes supported by the investigated wire were characterized using a reference dispersion scan.
The excitation position remained fixed in the laboratory frame, while the wire and detection head were translated together along the wire with a scanning step size of $\Delta x = \qty{0.1}{\milli\meter}$. 
This varied the excitation position relative to the wire while keeping the detection position fixed relative to the specimen.
The measurements were performed using an Innolas SpitLight Hybrid excitation laser with a pulse energy of approximately \qty{5}{\milli\joule} and a Tecnar two-wave mixing (TWM) / pulsed detection laser (PDL) detector.
At each scan position, 100 measurements were averaged at a pulse repetition rate of $f_\mathrm{rep}=\qty{100}{\hertz}$.

\autoref{fig:wire_dispersion_detail}(a) shows the measured spatiotemporal wavefield.
A two-dimensional Fourier transform \cite{Alleyne1991FT, Li2023RodDispersion} yields the frequency--wavenumber ($f$--$k$) spectrum shown in \autoref{fig:wire_dispersion_detail}(b), where several guided-wave branches are visible.
The enlarged view in \autoref{fig:wire_dispersion_detail}(c) compares the measured spectrum with theoretical dispersion curves calculated using GEWtool \cite{GEWtool} for an isotropic cylindrical waveguide.

The measured branches are mainly associated with longitudinal and flexural modes, while no clear torsional branches are observed.
This is consistent with the excitation and detection geometry.
In particular, the surface-normal displacement measurement is only weakly sensitive to the circumferential particle motion of torsional modes.

\begin{table}
    \centering
    \caption{Initial parameter estimates and optimized parameters used for the theoretical dispersion curves in \autoref{fig:wire_dispersion_detail}.}
    \begin{tabular}{
        l
        S[table-format=2.2]
        S[table-format=1.4]
        S[table-format=4.0]
        S[table-format=1.3]
    }
        \toprule
            & {\(E\) (\si{\giga\pascal})}
            & {\(\nu\)}
            & {\(\rho\) (\si{\kilogram\per\meter\cubed})}
            & {\(d\) (\si{\milli\meter})} \\
        \midrule
        initial
            & 70
            & 0.33
            & 2700
            & 2.5 \\
        optimized
            & 70.12
            & 0.3432
            & 2677
            & 2.511 \\
        \bottomrule
    \end{tabular}
    \label{tab:dispersion_material_characterization}
\end{table}

The material and geometric parameters used for the theoretical model were determined by maximizing the overlap between the rasterized theoretical dispersion curves and the measured dispersion spectrum.
The optimization was initialized using literature-based parameter estimates and converged to the values listed in \autoref{tab:dispersion_material_characterization}.
The optimized values should be regarded as effective model parameters rather than a unique material characterization. 
In particular, Young's modulus and density cannot be determined independently from the dispersion relation of the homogeneous isotropic model, since the elastic wave velocities depend on their ratio \(E/\rho\). 
Parameter uncertainties were also not evaluated.
In addition, the model assumes isotropic material behavior, whereas drawing-induced texture can lead to anisotropic elastic properties in metallic wires \cite{Zidani2016WireTexture}.
Nevertheless, the calculated curves reproduce the main measured branches sufficiently well to provide a reference dispersion model for the subsequent analysis.
The measured dispersion relation therefore serves as a basis for interpreting the spectral features observed in the later experiments.

\begin{figure*}[htbp]
    \centering
    \includegraphics[scale=1]{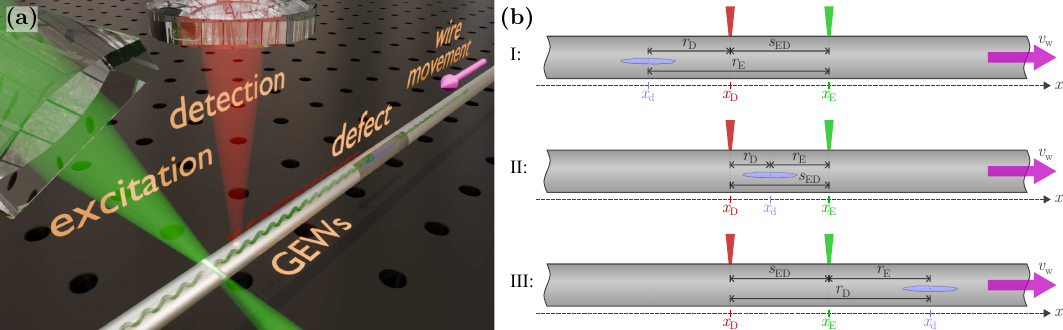}
    \caption{%
        Measurement principle and propagation geometry for guided-wave monitoring of a moving wire.
        (a) Excitation and detection remain fixed in the laboratory frame while the wire moves through the measurement region.
        (b) Schematic representation of the three relative defect positions considered in the analysis: the defect \(x_\mathrm{d}\) is located to the left of excitation and detection, between detection and excitation, or to their right.
        The distances \(r_\mathrm{E}\) and \(r_\mathrm{D}\) denote the excitation-to-defect and defect-to-detection propagation paths, respectively, and \(s_\mathrm{ED}\) denotes the fixed excitation--detection separation.
    }
    \label{fig:wire_setup}
\end{figure*}

\subsection{Fixed excitation and detection geometry}

The measurement principle is shown in \autoref{fig:wire_setup}. 
Guided elastic waves are generated by a pulsed laser focused to a line on the wire surface and detected by a two-wave-mixing \cite{Monchalin1985, Ing1991TWM} laser vibrometer at a fixed distance from the excitation position.
Both excitation and detection remain stationary in the laboratory frame, while the wire moves through the measurement region. 

Unlike a conventional guided-wave dispersion measurement, neither the excitation nor the detection position is scanned along the wire.
Instead, successive measurements are assigned to different material positions using the displacement of the wire between acquisitions.
For continuous motion at constant velocity $v_\mathrm{w}$, the spatial increment is given by \autoref{eq:spatial_sampling_intro}.
The same principle can also be applied when the wire is moved incrementally between measurements.

The resulting dataset can therefore be written as a function of wire position $x$ and propagation time $t$.
The spatial variation in this dataset is not caused by a moving sensor, but by changes in the measured wavefield as different parts of the wire pass the fixed excitation and detection positions.

\subsection{Response of an intact wire}

For an intact and approximately uniform wire, the propagation distance between excitation and detection remains constant as the wire moves through the measurement region.
At a fixed temporal frequency, the phase of the directly transmitted wave is therefore ideally independent of wire position.
In the corresponding spatiotemporal spectrum (\(f\)--\(\kappa\) spectrum), this contribution is consequently concentrated at \(\kappa=0\).

In practice, finite analysis windows, measurement noise, surface variations, and other small changes broaden the response around zero spatial frequency.
Pronounced components at finite \(\kappa\), such as those introduced by a localized scatterer, are therefore largely absent from the intact-wire baseline.

\subsection{Defect-scattered waves}

When a localized defect passes through the measurement region, part of the incident guided-wave field is scattered and may undergo mode conversion \cite{Pau2015WaveguideScattering, Xu2014ModeConversion, Zhang2019WireGW, Li2024ModeConversion}.
Consider an excitation position \(x_\mathrm{E}\), a detection position \(x_\mathrm{D}\), and a defect at \(x_\mathrm{d}\), with \(x_\mathrm{E}>x_\mathrm{D}\).
For an incident mode \(m\) and a scattered mode \(n\), the corresponding displacement contribution at angular frequency \(\omega\) can be written as \cite{Zhang2017Wire}
\begin{equation}
    u_{mn}(x_\mathrm{d},t) =
    A_{mn}
    \mathrm{e}^{
        \mathrm{i} \left[
        \omega t
        - k_m r_\mathrm{E}(x_\mathrm{d})
        - k_n r_\mathrm{D}(x_\mathrm{d})
        \right]
    },
    \label{eq:scattered_wave}
\end{equation}
where
\begin{align}
    r_\mathrm{E}(x_\mathrm{d})
        &= \left|x_\mathrm{d}-x_\mathrm{E}\right|, \\
    r_\mathrm{D}(x_\mathrm{d})
        &= \left|x_\mathrm{d}-x_\mathrm{D}\right|
\end{align}
are the excitation-to-defect and defect-to-detection propagation distances, respectively, and \(A_{mn}\) denotes the amplitude of the scattered contribution, including the mode-conversion efficiency.
Here, \(k_m\) and \(k_n\) denote the positive wavenumber magnitudes of the incident and scattered modes at the considered frequency.
The propagation direction is therefore contained in the position dependence of the positive path lengths \(r_\mathrm{E}\) and \(r_\mathrm{D}\), rather than in the signs of \(k_m\) and \(k_n\).

Although excitation and detection remain fixed, translation of the defect changes both propagation distances and therefore the phase of the scattered wave.
At a fixed temporal frequency, the corresponding spatial frequency is given by the phase change per unit change in defect position,
\begin{align}
    \kappa_{mn}
    &=
    \frac{\partial}{\partial x_\mathrm{d}}
    \left(
        k_m r_\mathrm{E}
        +
        k_n r_\mathrm{D}
    \right) \notag \\
    &=
    k_m \frac{\partial r_\mathrm{E}}{\partial x_\mathrm{d}}
    +
    k_n \frac{\partial r_\mathrm{D}}{\partial x_\mathrm{d}} .
    \label{eq:scattering_kappa}
\end{align}

Within each of the three geometrical regions shown in \autoref{fig:wire_setup}(b), the propagation distances vary linearly with \(x_\mathrm{d}\), and \(\kappa_{mn}\) is therefore constant for a given frequency and mode combination. 
Choosing the phase reference such that the position-independent phase offset is zero, the scattered-wave contribution can then be written within each region as
\begin{equation}
    u_{mn}(x_\mathrm{d},t) =
    A_{mn}
    \mathrm{e}^{\mathrm{i}\left(\omega t-\kappa_{mn}x_\mathrm{d}\right)} .
    \label{eq:scattered_wave_kappa}
\end{equation}
For \(x_\mathrm{D}<x_\mathrm{E}\), this results in three geometrical cases, corresponding to \autoref{fig:wire_setup}(b) rows I, II, and III, respectively,
\begin{equation}
    \kappa_{mn} =
    \begin{cases}
        -(k_m+k_n),
            & x_\mathrm{d}<x_\mathrm{D}, \\[3pt]
        -k_m+k_n,
            & x_\mathrm{D}<x_\mathrm{d}<x_\mathrm{E}, \\[3pt]
        +(k_m+k_n),
            & x_\mathrm{d}>x_\mathrm{E}.
    \end{cases}
    \label{eq:scattering_kappa_cases}
\end{equation}

The sign of \(\kappa\) may be reversed depending on the Fourier-transform convention; the relevant result is the transition between sums and differences of the modal wavenumbers.

For scattering without mode conversion, \(m=n\), the three cases reduce to

\begin{equation}
    \kappa_{mm} =
    \begin{cases}
        -2k_m, & x_\mathrm{d}<x_\mathrm{D},\\
        0,     & x_\mathrm{D}<x_\mathrm{d}<x_\mathrm{E},\\
        +2k_m, & x_\mathrm{d}>x_\mathrm{E}.
    \end{cases}
    \label{eq:same_mode_scattering}
\end{equation}

The spectral branches obtained in the monitoring measurement are therefore generally not identical to the ordinary modal dispersion curves \(k_m(f)\) of the wire.
Instead, they represent combinations of the wavenumbers of the incident and scattered modes.
Which of these possible mode combinations is observable in practice depends on the excitation of the incident mode, the scattering and mode-conversion efficiency \cite{Pau2015WaveguideScattering, Li2024ModeConversion, Zhang2017CylindricalScattering} at the defect, defect position, propagation losses, and the sensitivity of the detection system.

\subsubsection{Influence of wire motion}

The above relations neglect the movement of the wire during an individual ultrasonic propagation event.
In the laboratory frame, propagation along or against the wire motion changes the guided-wave velocity approximately from \(c_\mathrm{g}\) to \(c_\mathrm{g}\pm v_\mathrm{w}\), respectively, and causes a corresponding small shift of the modal wavenumber (Doppler effect).

For the experiments presented here, \(v_\mathrm{w}\ll c_\mathrm{g}\).
With wire velocities of at most \qty{1e-2}{\meter\per\second} and guided-wave velocities on the order of \qty{1e3}{\meter\per\second}, the relative correction is approximately \(10^{-5}\) or less and is therefore neglected.

\subsection{Local spectral representation}

The space--time ($x$--$t$) data are evaluated within a finite spatial window that is shifted along the wire. For each window position, a two-dimensional Fourier transform with respect to propagation time and wire position yields a local spatiotemporal spectrum, hereafter referred to as the monitoring spectrum (\(f\)--\(\kappa\) spectrum).

The spectral coordinates are the temporal frequency \(f\) and the angular spatial frequency \(\kappa\). The latter is distinguished from the modal wavenumber \(k\) obtained from a conventional dispersion measurement (as in \autoref{fig:wire_dispersion_detail}). As shown in \autoref{eq:scattering_kappa_cases}, \(\kappa\) describes the spatial phase variation of the complete scattering path and may therefore correspond to sums or differences of the wavenumbers of the incident and scattered guided-wave modes.

The appearance of such scattering-related branches within the moving analysis window is used as the defect indication in the following experiments.

\section{Experimental demonstration}

\begin{table*}
    \centering
    \begin{threeparttable}
        \caption{
            Overview of the measurement configurations used in this study.
            Discontinuous, step-by-step wire motion is denoted by \(\Delta\). 
        } 
        \label{tab:measurement_configurations}
        \begin{tabular}{lllS[table-format=3.2]S[table-format=2.0]S[table-format=2.1]}
            \toprule
            Measurement
            & Excitation 
            & Detection
            & {\(f_\mathrm{rep} (\si{\hertz})\)}
            & {\(v_\mathrm{w} (\si{\milli\meter\per\second})\)} 
            & {\(s_\mathrm{ED} (\si{\milli\meter})\)} \\
            \midrule 
    
            Reference dispersion
            & Innolas SpitLight Hybrid (\({\sim}\qty{5}{\milli\joule}\))
            & Tecnar TWM/PDL 
            & 100
            & {\(\Delta\)\tnote{a}} 
            & {scanned} \\
    
            Drilled hole scan
            & Innolas SpitLight Hybrid (\({\sim}\qty{10}{\milli\joule}\))
            & Tecnar TWM/PDL 
            & 100
            & 10 
            & 0.5 \\
    
            Continuous monitoring
            & Quantel Q-smart 850 (\({\sim}\qty{10}{\milli\joule}\))\tnote{b}
            & Tecnar TWM/PDL\tnote{c}
            & 10
            & 0.75 
            & 15 \\
    
            Enhanced-sensitivity mon.
            & Wedge HB 1064 (\({\sim}\qty{1}{\milli\joule}\))
            & BossaNova\tnote{d}\hspace{.25em} Tempo
            & 200
            & {\(\Delta\)\tnote{e}} 
            & 25 \\
            \bottomrule
        \end{tabular}
        \begin{tablenotes}
            \item[a] 100 averaged acquisitions per position
            \item[b] Combined with a neutral-density (ND) filter.
            \item[c] Another, almost identical system, but with a lower repetition rate.
            \item[d] Company acquired by Sound\&Bright.
            \item[e] 500 averaged acquisitions per position ($v_{\mathrm{w,eff}}\lesssim f_\mathrm{rep} \Delta x / n_\mathrm{avg}=\qty{0.04}{\milli\meter\per\second}$)
        \end{tablenotes}
    \end{threeparttable}
\end{table*}

\subsection{Wire samples and defects}

\label{sec:samples}
The investigated wires were manufactured from EN AW-1370 (\(\geq \qty{99.7}{\percent}\) Al) aluminum alloy.
Two types of artificial defects were investigated: drilled holes with well-defined geometry and filled defects that were subsequently subjected to wire drawing.

For the drilled-hole experiments, radial holes with a diameter of approximately \qty{0.11}{\milli\meter} were drilled directly into wires with a diameter of approximately \qty{2.5}{\milli\meter}.
Two hole depths were investigated: one extending approximately halfway through the wire cross-section and one extending through the complete wire cross-section.
These samples were used to study how a localized discontinuity affects the measured guided-wave field and its spectral representation.

The defects used for the monitoring experiments were introduced at an earlier stage of the drawing process.
At this stage, the wire diameter was approximately \SI{9}{\milli\meter}.
Holes were drilled into the wire and filled with either AlFeSi or Al$_2$O$_3$ powder of specified particle size before the first drawing step.
The wire was then drawn to a diameter of approximately \qty{2.5}{\milli\meter}, during which the inclusion particles were redistributed within the surrounding material without further fragmentation. 

\begin{figure}
    \centering
    \includegraphics[width=\linewidth]{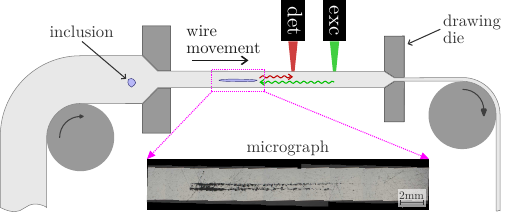}
    \caption{
        Schematic illustration of the wire-drawing process and a possible position of the guided-wave monitoring system between consecutive drawing stages.
        Excitation and detection remain fixed while the wire moves through the measurement region.
        The dashed box and connecting lines indicate the region enlarged in the micrograph, which shows a representative artificial Al$_2$O$_3$ defect after drawing, illustrating the morphology of the manufactured defects.
    }
    \label{fig:in-situ_wire_monitoring}
\end{figure}

Two resulting defect sizes were investigated.
The AlFeSi-filled sample contained a defect with a characteristic radial dimension of approximately \qty{200}{\micro\meter}, while the Al$_2$O$_3$-filled sample contained a smaller defect with a characteristic radial dimension of approximately \qty{50}{\micro\meter}.
The micrograph at the bottom of \autoref{fig:in-situ_wire_monitoring} illustrates the morphology of a representative Al$_2$O$_3$ defect after drawing.
The filled-defect samples were used for the monitoring experiments with both configurations described below. 

\subsection{Measurement configurations and hardware}

Four measurement configurations were used in this study.
They share the same basic laser-ultrasonic measurement principle with pulsed excitation, and two-wave-mixing (TWM) interferometric detection, but differ in excitation and detection hardware, excitation geometry, and wire motion.
Laser spot diameters and excitation line widths are on the order of \qty{1}{\milli\meter}, except for the enhanced-sensitivity configuration with a spot diameter and line-width of about \qty{0.1}{\milli\meter}. 
The main parameters are summarized in \autoref{tab:measurement_configurations}.
The individual configurations are described below where relevant.
All measurements presented in this study were performed under laboratory conditions.

\subsection{Drilled-hole measurement}

The drilled-hole samples were used to investigate how localized discontinuities of well-defined geometry affect the measured guided-wave field and its spectral representation. Measurements were performed on an intact wire and on wires containing the two drilled-hole geometries described in \hyperref[sec:samples]{Section \ref{sec:samples}}.

The wire moved continuously through fixed excitation and detection positions at \(v_\mathrm{w}=\qty{10}{\milli\meter\per\second}\). 
At a pulse repetition rate of \qty{100}{\hertz}, this corresponds to a spatial sampling interval of \(\Delta x=\qty{100}{\micro\meter}100\). 
The excitation and detection positions were separated by approximately 0.5 mm. In contrast to the other measurement configurations, excitation was focused to a spot using a convex lens rather than to a line using a cylindrical lens.

\begin{figure*}[htbp]
    \centering
    \includegraphics[scale=1]{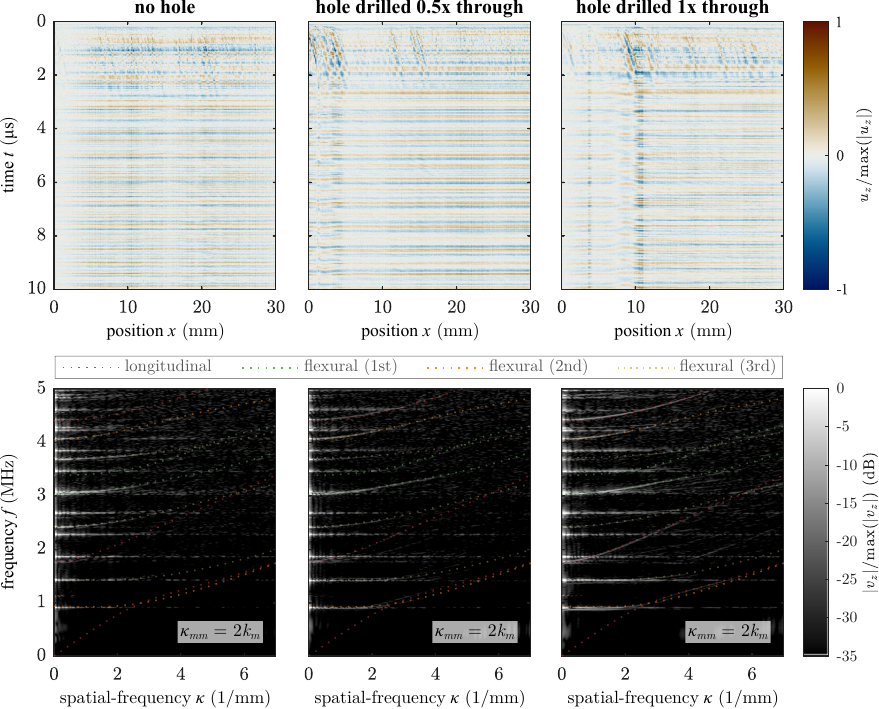}
    \caption{
        Drilled-hole measurement (see \autoref{tab:measurement_configurations}).
        Space--time (\(x\)--\(t\)) measurements and corresponding \(f\)--\(\kappa\) spectra for an intact wire and for wires containing radial holes with a diameter of approximately \qty{0.11}{\milli\meter}.
        The holes extended approximately to the wire centerline and through the complete wire cross-section, respectively.
        Selected calculated same-mode scattering relations, \(\kappa_{mm}=2k_m\), are superimposed on the spectra.
        For visualization, the space–time representations are restricted to \qty{30}{\milli\meter} and \qty{10}{\micro\second}, whereas the spectra are calculated using the complete \qty{60}{\milli\meter} scan range and the temporal interval from \SIrange{0}{50}{\micro\second}.
    }
    \label{fig:drilled_wire_scan}
\end{figure*}

The different excitation geometry and short excitation–detection separation should be considered when comparing the spectral response with that of the subsequent monitoring measurements. 
The corresponding results are presented in \autoref{fig:drilled_wire_scan} and discussed in \hyperref[sec:drilled-hole_results]{Section \ref{sec:drilled-hole_results}}.

\subsection{Continuous-motion monitoring setup}

For the monitoring measurements on wires containing artificial inclusions, excitation and detection remained fixed while the wire moved continuously through the measurement region at
\(v_\mathrm{w}=\qty{0.75}{\milli\meter\per\second}\).
The pulse repetition rate of \qty{10}{\hertz} resulted in a spatial sampling interval of \(\Delta x = \qty{75}{\micro\meter}\).

The excitation laser was focused to a line on the wire surface using a cylindrical lens.
Excitation and detection were separated by approximately \qty{15}{\milli\meter} along the wire axis.
The increased separation reduces the strong local and resonant contributions observed when excitation and detection are placed close together and provides a low-structure baseline in intact regions.

The wire moved continuously during acquisition, and successive time-domain signals were assigned to material positions according to the wire motion.
This configuration was used for the continuous monitoring measurements of the artificial defects.

\begin{figure*}[htbp]
    \centering
    \includegraphics[width=\linewidth]{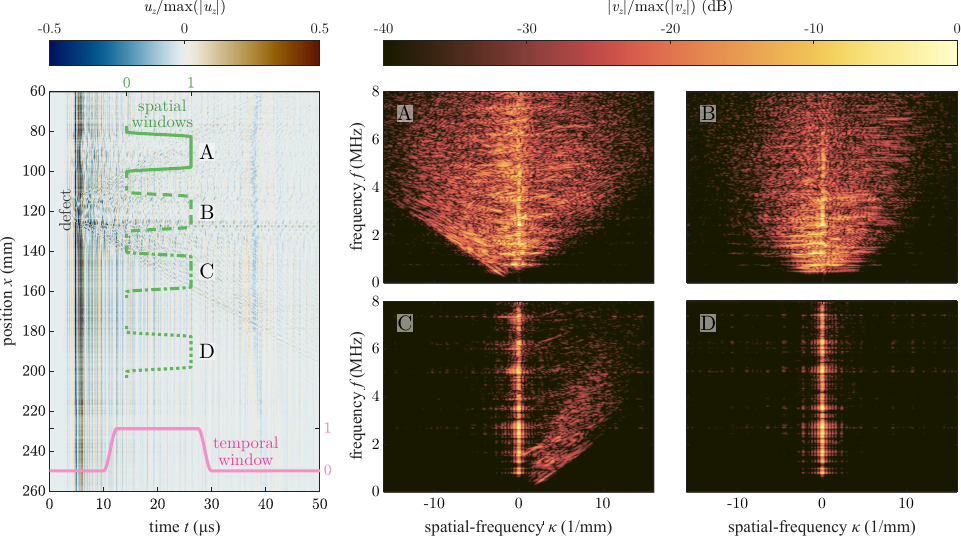}
    \caption{
        Continuous monitoring (see \autoref{tab:measurement_configurations}) of a wire containing an artificial AlFeSi defect with a characteristic radial dimension of approximately \qty{200}{\micro\meter}.
        Left: space--time ($x$--$t$) representation of the measured wavefield, with the \qty{20}{\milli\meter} spatial analysis windows A--D and the temporal analysis window indicated.
        Right: corresponding local $f$--$\kappa$ spectra for (A) the defect approaching the measurement region, (B) the defect within the measurement region, (C) the defect moving away, and (D) a position far from the defect.
    }
    \label{fig:cnt200_monitoring}
\end{figure*}

\subsection{Enhanced-sensitivity stop-and-go monitoring setup}

To investigate weaker scattering responses and access a larger frequency and spatial-frequency range at higher spectral resolution, an enhanced-sensitivity measurement configuration was used.
This configuration used the same basic excitation--detection geometry, but employed a Sound\&Bright Tempo two-wave-mixing interferometer for detection and a Bright Solutions Wedge HB 1064 laser for excitation with a pulse energy of approximately \qty{1}{\milli\joule}.
Compared to the continuous-monitoring setup, smaller excitation and detection spot sizes were used.

The Tempo interferometer employs a BSO photorefractive crystal, whereas the Tecnar detector used for the continuous measurements employs GaAs.
Two-wave-mixing interferometers based on BSO have been demonstrated for remote ultrasonic detection \cite{Hochreiner2013TWM}.
The photorefractive response time depends on the material and illumination conditions, but GaAs can provide substantially faster response than BSO \cite{Yeh1987PhotoCrystal, Bian1994PhotoCrystal, Lesaffre2007PhotoCrystal}, which is advantageous for moving surfaces, where the optical speckle field changes continuously.
Due to the limited ability of the Tempo system to follow these changes, measurements were performed in a stop-and-go manner.

The wire was moved in discrete steps of \qty{100}{\micro\meter} and held stationary during acquisition.
This additionally allowed for extensive signal averaging, with \num{500} measurements averaged at each position at a pulse repetition rate of \qty{200}{\hertz}.
Together with the smaller optical spots, this provided a higher signal-to-noise ratio and a larger usable frequency and spatial-frequency range.

The stop-and-go operation and extensive averaging come at the expense of a substantially lower effective scan speed (\(v_\mathrm{w,eff}\lesssim\qty{0.04}{\milli\meter\per\second}\)) than that of the continuous configuration.

\subsection{Signal processing}

For the continuous-motion measurements, the position of each acquired time-domain signal was inferred from the wire velocity and the pulse repetition rate.
Assuming a constant wire velocity, the position of the \(n\)-th acquisition is given by
\begin{equation}
    x_n = x_0 + n\frac{v_\mathrm{w}}{f_\mathrm{rep}} .
\end{equation}
No averaging was performed during the continuous-motion measurements.
For the stop-and-go measurements, the wire position was controlled directly using a stepper-motor-driven linear stage.

The drilled-hole measurements were evaluated separately using the complete \qty{60}{\milli\meter} scan range and a temporal window from \SIrange{0}{50}{\micro\second}.
For the subsequent defect-monitoring measurements, the acquired signals were arranged in an \(x\)–\(t\) representation and evaluated within a moving spatial window of \qty{20}{\milli\meter} and a temporal analysis window extending from \SIrange{10}{30}{\micro\second}.
The start of the window was chosen to suppress most contributions from the direct transmission path between excitation and detection.
For an excitation--detection separation ($s_\mathrm{ED}$) of approximately \SIrange{15}{25}{\milli\meter} (see \autoref{tab:measurement_configurations}), a guided-wave group velocity of approximately \qty{3000}{\meter\per\second} corresponds to a propagation time of about \SIrange{5}{8}{\micro\second}.
A window start at \qty{10}{\micro\second} therefore provides additional separation from the main directly transmitted wave packet.
The end of the temporal window was selected empirically to obtain a favorable signal-to-noise ratio in the resulting spectra.

Before transformation, tapered-cosine (Tukey) windows with a taper parameter of \num{0.25} were applied in both the temporal and spatial dimensions.
A two-dimensional Fourier transform of the windowed $x$--$t$ data was then used to obtain the local monitoring spectrum.
By shifting the spatial window along the wire, the spectral response was evaluated as a function of position.

\section{Results}

\subsection{Drilled-hole experiment}
\label{sec:drilled-hole_results}

\autoref{fig:drilled_wire_scan} compares the response of the intact wire with the responses obtained for the two drilled-hole geometries. 
For the intact wire, the corresponding \(f\)--\(\kappa\) spectrum contains a structured background with several nearly horizontal bands, indicating narrow-band contributions whose characteristic frequencies vary only weakly with wire position.

The half-depth hole produces only subtle changes relative to the intact reference. 
For the through-hole, additional position-dependent components are clearly visible in the \(x\)--\(t\) data and give rise to pronounced branch-like structures in the corresponding \(f\)--\(\kappa\) spectrum. 
For example, the branches associated with same-mode longitudinal wave scattering originating at around \qty{4.5}{\mega\hertz} or \qty{1.8}{\mega\hertz} are most pronounced in the through-hole spectrum and hardly visible in the no hole sample. 
The increasing spectral perturbation with hole depth demonstrates qualitatively that a localized discontinuity can introduce spatially varying guided-wave components.

Although some of these branches resemble conventional modal dispersion curves, their trajectories are consistent with the scattering relations derived in \autoref{eq:scattering_kappa_cases}. 
Because the excitation–detection separation in this experiment is only approximately \qty{0.5}{\milli\meter}, most sampled defect positions lie outside the excitation–detection interval. 
For scattering without mode conversion, the corresponding relation reduces to \(|\kappa_{mm}|=2k_m\).

Selected calculated same-mode scattering branches are superimposed on the measured spectra in \autoref{fig:drilled_wire_scan}. 
Several of the prominent inclined features closely follow these calculated trajectories, which is consistent with a contribution from scattering without mode conversion.

\subsection{Continuous monitoring of a \texorpdfstring{${\sim}\,\qty{200}{\micro\meter}$}{} defect}

\autoref{fig:cnt200_monitoring} shows the continuous-motion measurement of an AlFeSi defect with a characteristic radial dimension of approximately \qty{200}{\micro\meter}.
As the defect passes the fixed excitation and detection positions, additional structures appear in the $x$--$t$ representation.
The corresponding local monitoring spectra change strongly with the position of the spatial analysis window.
When the defect approaches the measurement region (A), scattering-related spectral features occur mainly at negative spatial frequencies ($\kappa$). 
The spectral content is nearly symmetrically distributed in terms of $\kappa$ as the defect is within the measurement region (B).
As the defect moves away from the measurement region (C), the spectral structure is concentrated over positive $\kappa$.
Far from the defect (D), the overall spectral amplitude is much lower and mainly concentrated around zero $\kappa$, representing a spectral baseline signal in the absence of a defect. 

The change in sign and shape of the spectral features as the defect passes the measurement region is consistent with the change of the scattering geometry described by 
\autoref{eq:scattering_kappa_cases}.
However, the spectral features appear as relatively broad, continuous structures, and individual scattering-related branches cannot be clearly distinguished.
The continuous evolution of the monitoring spectrum as the spatial analysis window is shifted along the wire is illustrated in Supplementary Video S1 \cite{Watzl2026Zenodo}.

\subsection{Enhanced-sensitivity monitoring of the \texorpdfstring{${\sim}\,\qty{200}{\micro\meter}$}{} defect}

\begin{figure}
    \centering
    \includegraphics[width=0.95\linewidth]{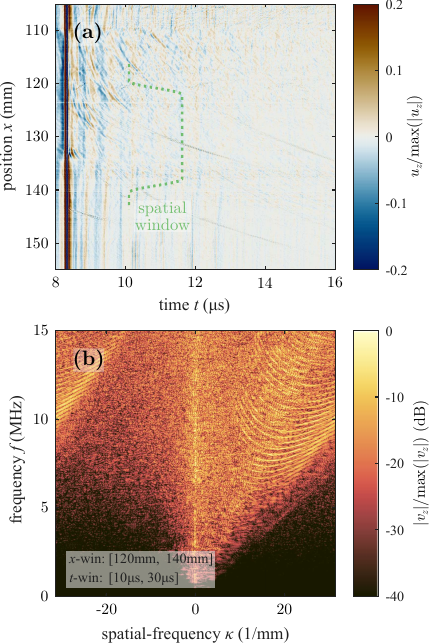}
    \caption{
        Measurement of a wire containing an artificial AlFeSi defect with a characteristic radial dimension of approximately \qty{200}{\micro\meter} using the enhanced-sensitivity configuration (see \autoref{tab:measurement_configurations}).
        (a) Space--time ($x$--$t$) representation of the measured surface-normal displacement with the \qty{20}{\milli\meter} spatial analysis window indicated.
        (b) Corresponding local $f$--$\kappa$ spectrum obtained by two-dimensional Fourier transformation of the windowed data.
    }
    \label{fig:hrm200_wire_monitoring}
\end{figure}

To investigate the individual scattering-related branches in more detail, the wire sample with the approximately \qty{200}{\micro\meter} AlFeSi defect was also measured using the enhanced-sensitivity configuration (\autoref{tab:measurement_configurations}).
The resulting $x$--$t$ representation and local monitoring spectrum are shown in \autoref{fig:hrm200_wire_monitoring}.
The corresponding continuous evolution of the monitoring spectrum is shown in Supplementary Video S2.

Inclined defect-related components are clearly visible in the space--time data within the selected spatial window.
In contrast to the relatively diffuse spectral structures observed in the continuous-motion measurement, several individual scattering-related branches can now be clearly distinguished 
in the monitoring spectrum.
These curved branches extend over a considerably broader frequency and spatial-frequency range, with spectral features remaining visible up to approximately \qty{15}{\mega\hertz}.

The visible branches at negative \(\kappa\) around \SIrange{10}{15}{\mega\hertz} in \autoref{fig:hrm200_wire_monitoring}(b) are ascribed to aliasing due to the limited spatial sampling rate (\(\pi/\Delta x = \qty{31.4}{\milli\meter^{-1}}\)).

\subsection{Enhanced-sensitivity monitoring of the \texorpdfstring{${\sim}\,\qty{50}{\micro\meter}$}{} defect}

\begin{figure}
    \centering
    \includegraphics[width=0.95\linewidth]{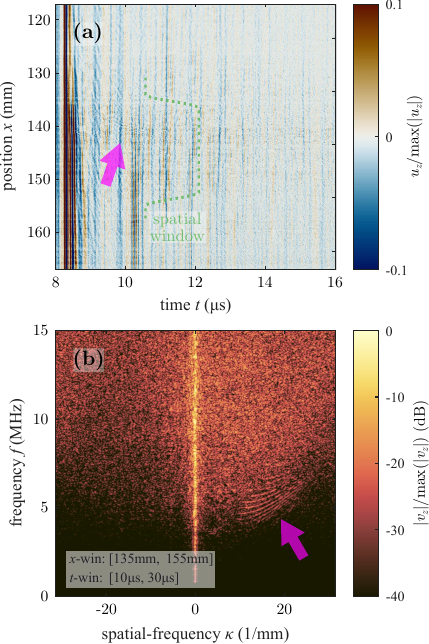}
    \caption{
        Measurement of a wire containing an artificial Al$_2$O$_3$ defect with a characteristic radial dimension of approximately \qty{50}{\micro\meter} using the enhanced-sensitivityconfiguration (see \autoref{tab:measurement_configurations}).
        (a) Space--time ($x$--$t$) representation of the measured surface-normal displacement with the \qty{20}{\milli\meter} spatial analysis window indicated.
        (b) Corresponding local $f$--$\kappa$ spectrum obtained by two-dimensional Fourier transformation of the windowed data.
        Arrows indicate the corresponding defect-related localized features. 
    }
    \label{fig:hrm50_wire_monitoring}
\end{figure}

The Al$_2$O$_3$ defect with a characteristic radial dimension of approximately \qty{50}{\micro\meter} was first investigated using the continuous-motion configuration.
In this measurement, no clear defect-related structure could be identified in either the space--time representation or the corresponding local spectra.
The measured response was similar to the intact baseline, and the defect could therefore not be reliably identified with this configuration.
Since no distinct defect indication was observed, the continuous-motion measurement is not shown separately.

The same defect was subsequently measured using the enhanced-sensitivity configuration, as shown in \autoref{fig:hrm50_wire_monitoring}.
In the space--time representation in \autoref{fig:hrm50_wire_monitoring}(a), only a weak localized disturbance is visible near the expected defect position.
Compared with the response of the approximately \qty{200}{\micro\meter} defect (\autoref{fig:hrm200_wire_monitoring}), the perturbation is considerably weaker and is difficult to distinguish from the surrounding signal based on the time-domain data alone.

In contrast, the corresponding monitoring spectrum in \autoref{fig:hrm50_wire_monitoring}(b) contains a distinct spectral feature at positive spatial frequencies that is clearly separated from the surrounding spectral background.
The defect-related response is therefore considerably more apparent in the spectral representation than in the original space--time data.

The enhanced-sensitivity measurement consequently provides a spectral indication associated with the approximately \qty{50}{\micro\meter} defect, although no comparable indication was obtained with the continuous-motion configuration.
The evolution of the monitoring spectra for the stop-and-go and continuous-motion measurements is illustrated in Supplementary Videos S3 and S4, respectively.
This result also illustrates the benefit of evaluating the local monitoring spectrum rather than relying only on the visibility of a defect-related signal in the space--time data.

\section{Discussion}

\subsection{Interpretation of the monitoring spectrum}
\label{sec:monitoring_discussion}

The monitoring spectra should not be interpreted as conventional guided-wave dispersion diagrams.
While conventional dispersion branches represent the modal wavenumbers \(k_i(f)\), the scattering-related branches in the monitoring spectra represent combinations of the incident and scattered modal wavenumbers.
As derived in \autoref{eq:scattering_kappa_cases}, the measured spatial frequency \(\kappa\) depends on the position of the defect relative to excitation and detection and may contain sums or differences of modal wavenumbers.

\begin{figure}
    \centering
    \includegraphics[width=0.9\linewidth]{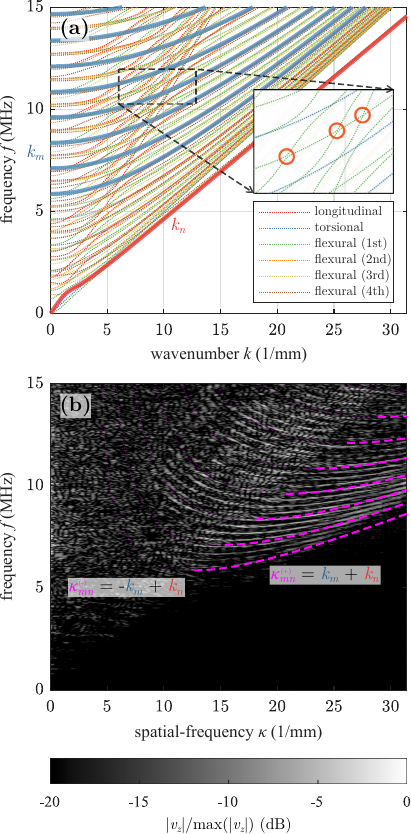}
    \caption{%
        Comparison of calculated \cite{GEWtool} modal dispersion and scattering relations with the enhanced-sensitivity measurement of the approximately \(\qty{200}{\micro\meter}\) AlFeSi defect.
        (a)~Calculated guided-wave dispersion curves of the investigated wire, with the modes \(k_m\) and \(k_n\) used to form the illustrated scattering combinations highlighted.
        The inset shows an enlarged region containing several osculations (avoided crossings) of neighboring dispersion branches.
        (b)~Measured local \(f\)--\(\kappa\) spectrum with corresponding difference and sum combinations of \(k_m\) and \(k_n\) superimposed. 
    }
    \label{fig:scattering_modes}
\end{figure}

This behavior is clearly visible in the continuous-monitoring measurement in \autoref{fig:cnt200_monitoring}.
When the defect approaches the measurement region, the defect-related response occurs predominantly at negative spatial frequencies, whereas positive spatial frequencies dominate after the defect has passed the measurement region.
The sign of \(\kappa\) therefore contains information about the relative defect position and may be useful for localization.
When the spatial analysis window overlaps more than one geometrical case, contributions from the corresponding scattering relations can occur simultaneously.

The spectrum obtained from the enhanced-sensitivity measurement in \autoref{fig:hrm200_wire_monitoring}(b), reproduced in \autoref{fig:scattering_modes}(b), contains features consistent with both difference and sum combinations of the selected modal wavenumbers. 
The spatial analysis window spans defect positions corresponding to cases II and III in \autoref{fig:wire_setup}(b) and \autoref{eq:scattering_kappa_cases}, so both types of scattering branch can occur within the same local spectrum.
The calculated combinations are consistent with the shapes of several of the prominent measured spectral features and support the interpretation of the observed structures as defect-scattering branches rather than ordinary modal dispersion curves.

A unique assignment of the observed spectral branches to fixed mode indices is complicated by the large number of possible mode combinations and by osculations (i.\,e.\ avoided crossings) of the calculated dispersion curves.
At an osculation, neighboring eigenmodes exchange modal character \cite{Kausel2015, Gravenkamp2023}, and the measured response may therefore follow the modal character across different numerically traced branches.
The comparatively smooth torsional branches in \autoref{fig:scattering_modes} were selected only to illustrate the \(k_m\pm k_n\) relations without this additional complication.
This interpretation remains a hypothesis and requires further investigation.

The spectral shape may also contain information beyond the presence and position of a defect.
Different defect geometries \cite{Li2024ModeConversion,Zhang2017CylindricalScattering} or materials may produce different mode-conversion patterns and therefore different spectral signatures.
Whether such features can be used for defect classification remains to be investigated.

\subsection{Influence of measurement configuration and detection capability}

The measurement configuration and defect geometry both have a strong influence on the observed spectral response.

The pronounced nearly horizontal narrow-band features observed in the drilled-hole measurements (\autoref{fig:drilled_wire_scan}) are tentatively attributed to local resonant or near-field contributions favored by the short excitation–detection separation. 
Their approximately constant temporal frequency is consistent with a resonant response, while their finite extent in \(\kappa\) reflects spatial variations in the measured amplitude or coupling and should not be interpreted as the modal wavenumber of the resonance. 
Increasing the excitation–detection separation in the subsequent monitoring measurements reduces this structured background.

The agreement between several measured and calculated same-mode scattering branches in \autoref{fig:drilled_wire_scan} suggests a substantial contribution from scattering without mode conversion. 
The comparatively regular geometry of the drilled holes may favor such same-mode scattering, whereas the more complex geometry of the filled defects after drawing may produce stronger mode conversion and consequently a more complex spectral response. 
This interpretation remains qualitative, since the corresponding modal scattering coefficients were not determined independently. 
Furthermore, differences in excitation geometry and excitation--detection separation complicate a direct comparison of the drilled-hole and inclusion measurements. 
These measurements should therefore not be interpreted as a direct comparison of defect severity.

The measurements with the two configurations should likewise not be interpreted as a controlled comparison of acquisition speed or sensitivity, since the configurations differ simultaneously in excitation and detection hardware, optical spot size, repetition rate, and averaging.
The continuous configuration demonstrates monitoring during uninterrupted wire motion, whereas the enhanced-sensitivity configuration provides a higher signal-to-noise ratio and a larger usable frequency and spatial-frequency range for investigating weaker scattering responses.
The approximately \qty{200}{\micro\meter} defect produced a clear indication with both configurations, whereas no reliable indication of the approximately \qty{50}{\micro\meter} defect was obtained with the continuous configuration.
For the smaller defect, a spectral indication became visible with the enhanced-sensitivity configuration and was considerably easier to identify in the monitoring spectrum than in the corresponding space--time data (\autoref{fig:hrm50_wire_monitoring}).

The enhanced-sensitivity configuration could not simply be transferred to continuous motion with the available hardware.
In particular, the Sound\&Bright Tempo interferometer employs a BSO photorefractive crystal, whereas the Tecnar detector used for continuous monitoring employs GaAs.
The photorefractive response of GaAs can be substantially faster than that of BSO, which is advantageous for following the rapidly changing speckle field of a moving surface \cite{Yeh1987PhotoCrystal,Lesaffre2007PhotoCrystal,Bian1994PhotoCrystal,Hochreiner2013TWM}.

These measurements do not establish a quantitative detection limit.
Only a limited number of artificial defects were investigated, and the measured response is expected to depend on defect size, shape, orientation, material, and position within the wire.
The approximately \qty{50}{\micro\meter} result should therefore be regarded as a demonstrated spectral indication for the investigated defect rather than as a general sensitivity limit.
Measurements at industrial wire speeds and with larger, statistically representative defect populations are required to determine the practical detection capability of the method.

\subsection{Towards in-line monitoring}

The monitoring concept is compatible with measurements between consecutive wire-drawing stages, as illustrated in \autoref{fig:in-situ_wire_monitoring}.
The spectral analysis does not require a complete scan of the wire, but only the data contained within the finite spatial analysis window.
For continuous operation, this window can be implemented as a rolling buffer containing the most recent measurements, where each new acquisition replaces the oldest one and the monitoring spectrum is updated continuously.
If the measurement position is located sufficiently far upstream of the next drawing die, a defect indication could therefore be obtained before the affected wire section reaches the following reduction step, allowing the process to be stopped in time before further deformation at the next drawing step potentially leads to wire breakage.

The present measurements were performed at substantially lower wire velocities than those encountered in industrial drawing.
Future work should therefore focus on measurements at higher wire speeds, defect classification, and validation using a larger set of defects.
For example, a sampling interval of about \qty{100}{\micro\meter} at a wire velocity of \qty{10}{\meter\per\second} would require an acquisition repetition rate of \qty{100}{\kilo\hertz}. 
Industrial implementation may therefore require a reduced spatial bandwidth, or transducers supporting substantially higher repetition rates. 
Alternatively, higher wire speeds could be accommodated by increasing the spatial sampling interval and accepting spatial aliasing. 
In this case, spectral features are folded into the observable wavenumber range rather than being completely lost. 
The aliased spectrum shown in \autoref{fig:hrm200_wire_monitoring} demonstrates that characteristic spectral features can remain identifiable despite aliasing, albeit with reduced interpretability.

The present experiments use laser ultrasound because its broadband, contact-free excitation and detection are well suited to studying the guided-wave response over a wide frequency range. 
The monitoring principle itself is not restricted to laser ultrasound, and other contact-free transducers such as EMATs \cite{Rossteutscher2024RopeEMAT, Park2020WireInspection} may be suitable for industrial implementation.
Eddy-current inspection represents another established option for conductive wires \cite{Bae2001WireEddyCurrent}. 
The present study does not provide a direct performance comparison between these techniques, which would require measurements on the same defect population under comparable operating conditions.

\section{Conclusion}

A guided-wave monitoring concept was demonstrated in which the translation of a wire provides the spatial sampling for a local spatiotemporal spectrum of defect-scattered elastic waves.
The monitoring spectrum differs from a conventional dispersion spectrum because its scattering-related spectral branches result from combinations of the incident and scattered modal wavenumbers.
The approximately \qty{200}{\micro\meter} defect produced a clear position-dependent spectral indication during continuous wire motion, with the sign of \(\kappa\) changing as the defect passed the measurement region.
The enhanced-sensitivity measurement of this defect additionally resolved multiple scattering branches whose trajectories are consistent with combinations of the incident and scattered modal wavenumbers.
For the approximately \qty{50}{\micro\meter} defect, no reliable indication was obtained with the continuous configuration, whereas the enhanced-sensitivity measurement produced a distinct spectral feature that was considerably more apparent than the corresponding disturbance in the time-domain data.
The present measurements do not establish a quantitative detection limit, but demonstrate that local spectral analysis can improve the visibility of weak defect-scattered signals and provide information beyond a simple defect indication.
The finite moving analysis window also permits implementation as a continuously updated rolling buffer, providing a basis for future validation at industrial wire speeds and with larger, statistically representative defect populations.

\section*{Acknowledgements}

Large parts of this study were presented at the \emph{Guided Ultrasonic Waves: Emerging Methods (GUWEM) Workshop 2026}. 
A summary of the work was published in the conference book of abstracts as:
G.~Watzl, W.~Haderer, D.~Katzler, J.~Kronsteiner, C.~Grünsteidl, \enquote{Guided wave dispersion monitoring for defect detection in moving wires}, p. 16, \url{https://doi.org/10.26272/opus4-66236}.
The present article provides the complete methodology, results, and discussion.

The authors gratefully acknowledge the developers and maintainers of the open-source software tools used in this work \cite{Crameri2018, Crameri2020, GEWtool}. 
In particular, we thank Daniel Kiefer, the main developer of \texttt{GEWtool} \cite{GEWtool}, which was used extensively in this work for guided wave dispersion calculations. 

The authors used generative AI (OpenAI; GPT-5 \& GPT-6) in the scientific writing process to improve language, grammar, and clarity. 
All AI-assisted text was thoroughly reviewed and revised by the authors, who take full responsibility for the content of the manuscript. 
No generative AI tools were used to create or modify figures or experimental data.

\funding

This work is funded by the Austrian Research Promotion Agency (FFG) within the framework of the COMET program and the research project \enquote{PROduction and processing of METals for High-performance, Energy Efficiency, environmental protection and Sustainability} (ProMetHeus) (Grant No. FO999904919), and the government of Upper Austria under the FTI program \enquote{{\selectlanguage{naustrian}Effizienz und QUAlität --- Innovative photonische Methoden zur Materialcharakterisierung und Prozessoptimierung}} (EQUAMP).

\conflict
The authors declare no conflicts of interest.

\dataavailability

The data necessary for reproducing the results in this article, together with supplementary videos illustrating the evolution of the local monitoring spectra, are freely available in Zenodo: \href{https://doi.org/10.5281/zenodo.24112572}{https://doi.org/10.5281/zenodo.24112572} \cite{Watzl2026Zenodo}.

\subsection*{Supplementary videos}
The supplementary videos illustrate the evolution of the local monitoring spectrum as a 20 mm spatial analysis window is shifted along the measured space–time data.
\begin{description}
    \item[Video S1:]  Continuous-motion monitoring of the approximately \qty{200}{\micro\meter} AlFeSi defect (\autoref{fig:cnt200_monitoring}).
    \item[Video S2:] Enhanced-sensitivity stop-and-go monitoring of the approximately \qty{200}{\micro\meter} AlFeSi defect (\autoref{fig:hrm200_wire_monitoring}).
    \item[Video S3:] Enhanced-sensitivity stop-and-go monitoring of the approximately \qty{50}{\micro\meter} Al$_2$O$_3$ defect (\autoref{fig:hrm50_wire_monitoring}).
    \item[Video S4:] Continuous-motion monitoring of the approximately \qty{50}{\micro\meter} Al$_2$O$_3$ defect, for which no reliable defect indication was obtained.
\end{description}

\authorcontrib

\textbf{G.~Watzl}: Data curation (lead); Formal analysis (lead); Investigation (lead); Methodology (equal); Visualization (lead); Software (lead); Writing --- original draft (lead); Writing --- review \& editing (lead). %
\textbf{W.~Haderer}: Investigation (supporting). %
\textbf{K.~Meirer}: Investigation (supporting). %
\textbf{E.~Scherleitner}: Supervision (supporting); Writing --- review \& editing (supporting). %
\textbf{D.~Katzler}: Conceptualization (equal); Investigation (supporting); Resources (lead). %
\textbf{J.~Kronsteiner}: Conceptualization (supporting); Funding acquisition (equal); Project administration (equal). %
\textbf{C.~Gr\"{u}nsteidl}: Conceptualization (lead); Writing --- review \& editing (equal); Funding acquisition (equal); Investigation (supporting); Methodology (equal); Project administration (equal); Supervision (lead). %

\printbibliography

\end{document}